# Sevenfold symmetry in real and reciprocal space

Cyril Guedj
Univ. Grenoble Alpes, CEA, Leti, F-38000 Grenoble, France.
cguedj@cea.fr ; https://orcid.org/0009-0004-9506-9875

***Abstract*— While fivefold symmetries have been extensively investigated in both real and reciprocal space, the exploration of sevenfold symmetry presents significantly greater challenges. Here experimental and theoretical results are provided for the sevenfold rotational symmetry in 3D space, using a novel method to increase the spatial resolution and to compute the diffractogram, the S-Dirac method. In reciprocal space, the 7-fold diffractograms are mainly characterized by a central ring of 14 spots. Experimentally, the wide range of possible distortions in real space leads to unexpected variations in reciprocal space, which are clearly visible through temporal or spatial averaging. This general methodology applies to a broad range of structural studies, for industrial and scientific applications.**

The most complex structures such as quasicrystals may be analyzed by transmission electron microscopy (TEM) but no experimental diffractogram showing sevenfold symmetry has been published yet. [1-5] The study of sevenfold symmetry presents unique challenges, particularly in integrating this symmetry into periodic structures and understanding its implications in various scientific domains. The recent discovery of sevenfold symmetrical patterns in certain protein assemblies has opened up new questions about the role of "forbidden" symmetries in biological systems. This connects crystallography to broader questions in structural biology.[6]

A particularly interesting case study comes from metallic glass research, where sevenfold coordination appears as a signature of certain high-stress deformation zones. This has implications for understanding mechanical properties and failure mechanisms.[7] Sevenfold symmetry is also observed in certain carbon nanostructures, such as negatively curved nanographenes and carbon schwarzites. These structures incorporate heptagons into their lattice, inducing negative curvature and leading to unique properties and potential applications in nanotechnology.[8-11] In graphene, sevenfold symmetry appears in the form of heptagon-pentagon pairs, which are topological defects that can influence the material's properties. These defects can lead to the formation of wrinkles and other structural changes that affect the mechanical and electronic properties of graphene. In the study of soft matter [12-13], local five- and sevenfold symmetries have been observed around point defects. These symmetries play an important role in their properties and potential applications. At grain boundaries and interfaces, we sometimes observe transient sevenfold coordination [14-15]. These structures play a crucial role in grain boundary migration and recrystallization processes. Sevenfold structures are the pieces of the puzzle necessary to accommodate the elastic energy into a system. Experimental results demonstrating sevenfold symmetry in chemistry are quite rare [16-17]. Distorted seven-membered rings may be found in ternary borides, carbides and borocarbides such as the $YCrB_4$, $ThB_4$, $ThMoB_4$, $Y_2ReB_6$ structure types.[18] Heptagonal phases can also have 2D quasiperiodicity approximants such as the metastable $\gamma$-Ga which can be obtained from supercooled liquid gallium at atmospheric pressure.[19] Sevenfold symmetric silver nanowheels have shown an original cluster-in-cluster structure, with heptacoordinated $MoO_4^{2-}$, but the resulting crystal structure is either tetragonal or monoclinic. [20]

These results in various fields demonstrate that sevenfold symmetry is rare in nature, in agreement with theoretical considerations.

Sevenfold symmetry operations are incompatible with repetition by a lattice, due to crystallographic restriction theorem [21]. No regular or semi-regular polyhedra (Platonic or Archimedean solid) could exist with rotational symmetry larger than 5-fold in 2D or 3D spaces. Hu et al. investigated the 7m space group [22] to describe the possible sevenfold symmetry in quasicrystals, but no matching observation has ever been reported yet. Heptagonal structures with Laue groups -72/m or -7 possess heptagonal structures, but only a few approximants such as borocarbides are known, and no tetrakaidecagonal quasicrystal has been found yet.[23] The five 3D heptagonal point groups of order $k$ and the twenty-two corresponding 7D heptagonal space groups are provided by Rabson et al.[24] Quasicrystals (QCs) could exhibit the forbidden rotational symmetries in the conventional crystallography due to the ordered yet aperiodic atomic arrangement. Heptagonal (tetrakaidecagonal) tilings and heptagonal structures in quasicrystals have been obtained theoretically but not experimentally [23].

The possibility of 7-fold symmetries has been theoretically predicted by Von Carl Hermann [25]. A crystallographically irreducible 7-fold symmetry is possible only in hyperspaces having 6 dimensions, or more if the symmetry is intransitive. With the appearance of structure involving curved sheets, non-Euclidien crystallography concepts have been proposed and the 732 and 73m space groups have been proposed by Alan L. Mackay [26]. The possible 7-fold symmetry has been studied by T.Y. Fan [27]. His idea consists in building an artificial 6 dimensional space using phonons and phasons, but no experimental result has ever validated this theoretical solution.

The construction of heptagonal quasicrystals in our Euclidian space may be obtained by manual tiling. The diffraction patterns can be obtained optically using a laser pointer [28]. A tiling method for the construction of the sevenfold symmetry in quasicrystals has been published by A.E. Madison.[29-30] The derived tilings consist of characteristic patterns with seven-pointed stars, which have never been observed experimentally. The basic geometrical construction of heptagonal tiles is detailed by A. Wünsche [31]. The regular star-heptagons and semi-regular star-heptagons may be used as elementary building blocks. The spatial extension of heptagonal shapes induces overlaps and gaps, and there is a great number of possible variations, analogs to Penrose tiles. Here these convenient methods are used to build ideal heptagons where atoms are placed at relevant vertices.

The classical method to compute the numerical diffractogram from an image consists in performing the Fourier transform of the real space image [32], for instance using the imageJ software.[33] In the case of TEM, the computation of a diffractogram from a real space image also classically requires a Fourier transform.[34], such as the Fast Fourier Transform (FFT). The detailed physics of image formation is explained by Reimer [35]. In general, the HRTEM or HRSTEM image is not directly related to the atomic positions, but the theoretical image may be computed by including all the experimental parameters into the simulation. In the weak phase approximation, for instance with ultrathin layers such as monoloayers, the atomic positions can be directly related to the spots of the image with proper instrumental setup, which simplifies the analysis.

Enhancing spatial resolution and the precision of atomic positioning necessitates the use of advanced data analysis techniques. For this purpose, the rigorously demonstrated mathematical background of the “sparse spikes super-resolution on thin grids” methodology has been developed by V. Duval and G. Peyré. [36-37]. An improved super-resolution methodology to recover sparse vectors from low-resolution measurements has been further proposed by C. Poon and G. Peyré. [38] In the same direction, we propose an improved method to obtain the atomic positions from an experimental high-resolution TEM or STEM image using the sparse-Dirac (S-Dirac) approach [39]. This method has been successfully applied to the analysis of the structure and the transformation mechanisms of 2D materials. [40] The S-Dirac algorithm basically consists in drastically denoising the HRTEM or HRSTEM image, before replacing the spots by Diracs located at the most probable locations of atoms. These Diracs are sparse vectors extracted from the measurement. Then the super-resolved image is enlarged by padding with a dark background, and the FFT is performed to obtain the S-Dirac super-resolved diffractogram. This methodology has been verified and validated on hundreds of experimental and theoretical cases, by comparison with published and simulated references, with a success rate of 100 %. From a numerical point of view, here the real spaces images are obtained with a distance between atoms of 32 pixels. A padding with a dark background up to 8192 x 8192 pixels is applied before FFT to obtain a clear and precise diffractogram, either theoretical or experimental, providing sufficient precision and spatial resolution for realistic applications.

The application of the S-Dirac methodology to a perfect heptagonal distribution of atoms provides the Fig. 1 *top*. This pattern is the signature in the reciprocal space of a perfect heptagonal arrangement of atoms in real space. This diffractogram consist in a central ring with 14 spots, surrounded with rings of 7, 14, or 21 spots + additional spots arranged in a complex structure. The singularity of the pattern is remarkable. Two heptagons horizontally connected side by side (12 atoms) produce the bottom diffractogram of Fig. 1. The geometrical method of Wünsche [31] provides the 8 cells distribution of 7-fold distorted heptagons (35 black atoms) and the corresponding S-Dirac diffractogram (Fig.2). The growth of this theoretical crystal provides the Fig.3 (84 atoms), where the diffractogram becomes more blurry around the corners because of the relative misorientations of the constitutive heptagons. The corner blurring increases with the size of the theoretical heptagonal crystal. In most cases, the diffractogram is dominated by a central ring of 14 spots, which provides a simple and easy signature to identify the sevenfold symmetry in reciprocal space for practical applications.

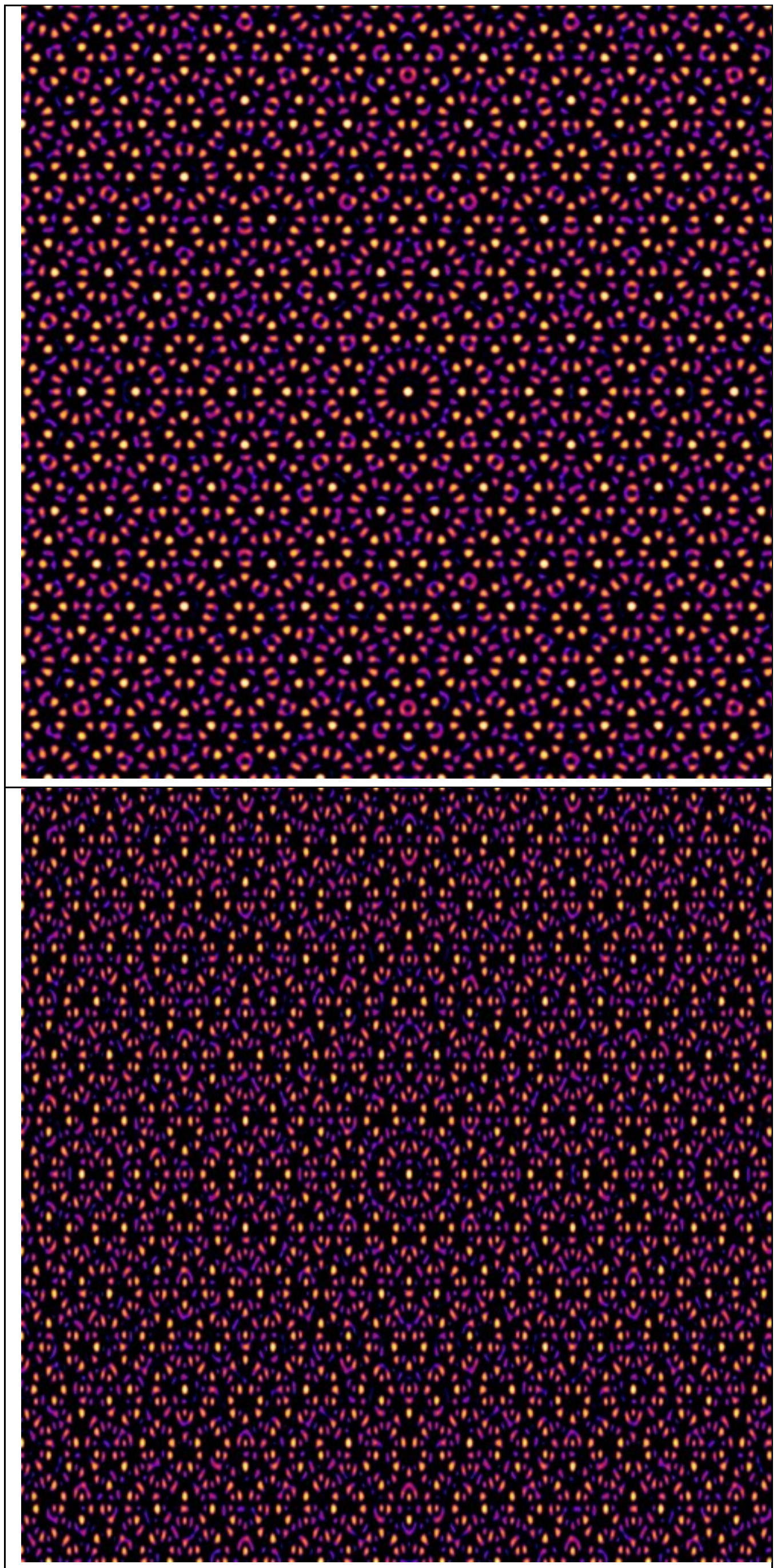

**Fig.1.**

*Top:* Super-resolved diffractogram of a perfect heptagonal distribution of 7 atoms.

*Bottom:* Super-resolved diffractogram of 2 heptagons horizontally connected (12 atoms).

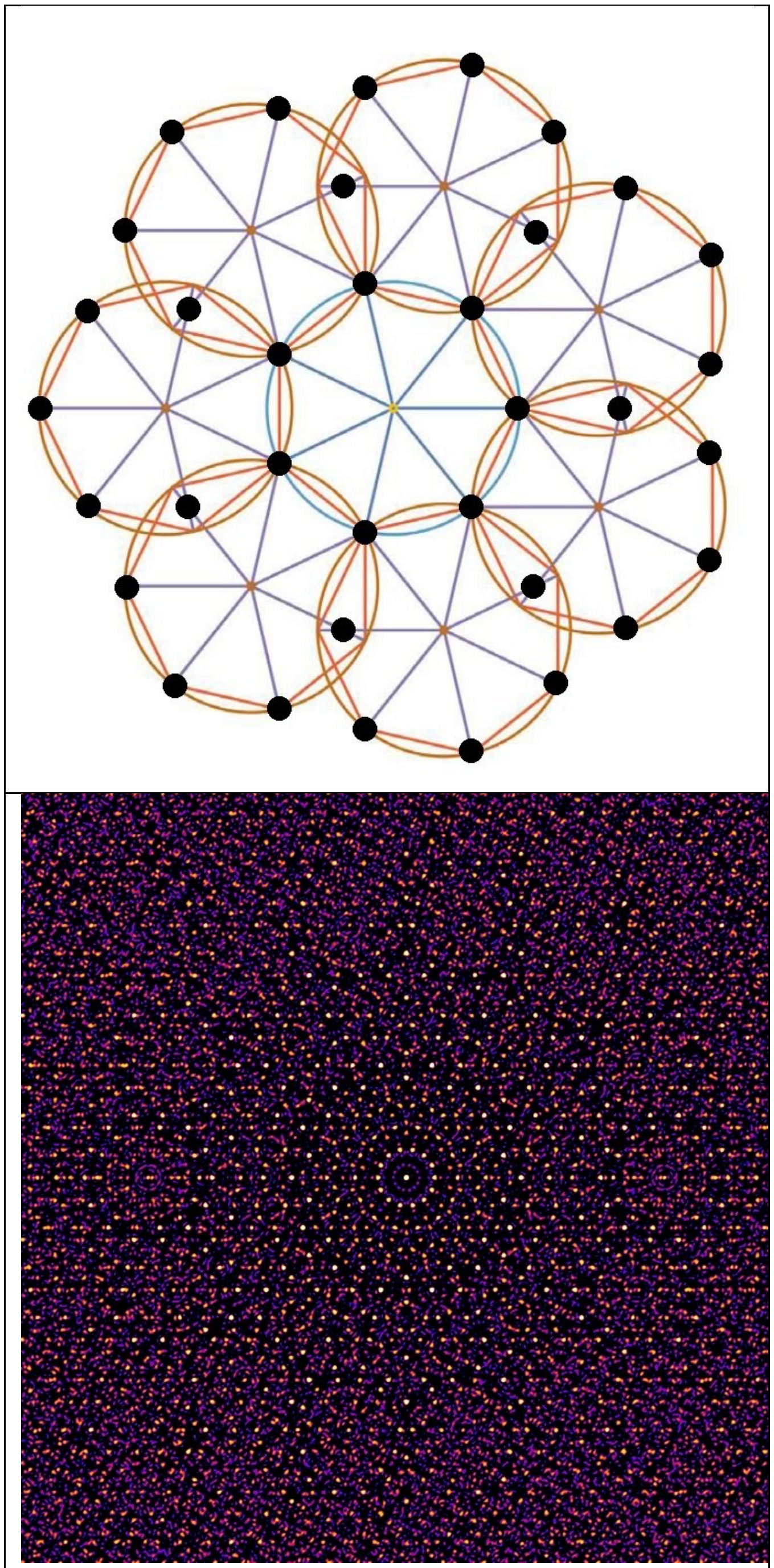

**Fig.2.** *Top:* description of the 8 cells distribution of 7-fold distorted heptagons (35 black atoms) and the corresponding super-resolved diffractogram (bottom).

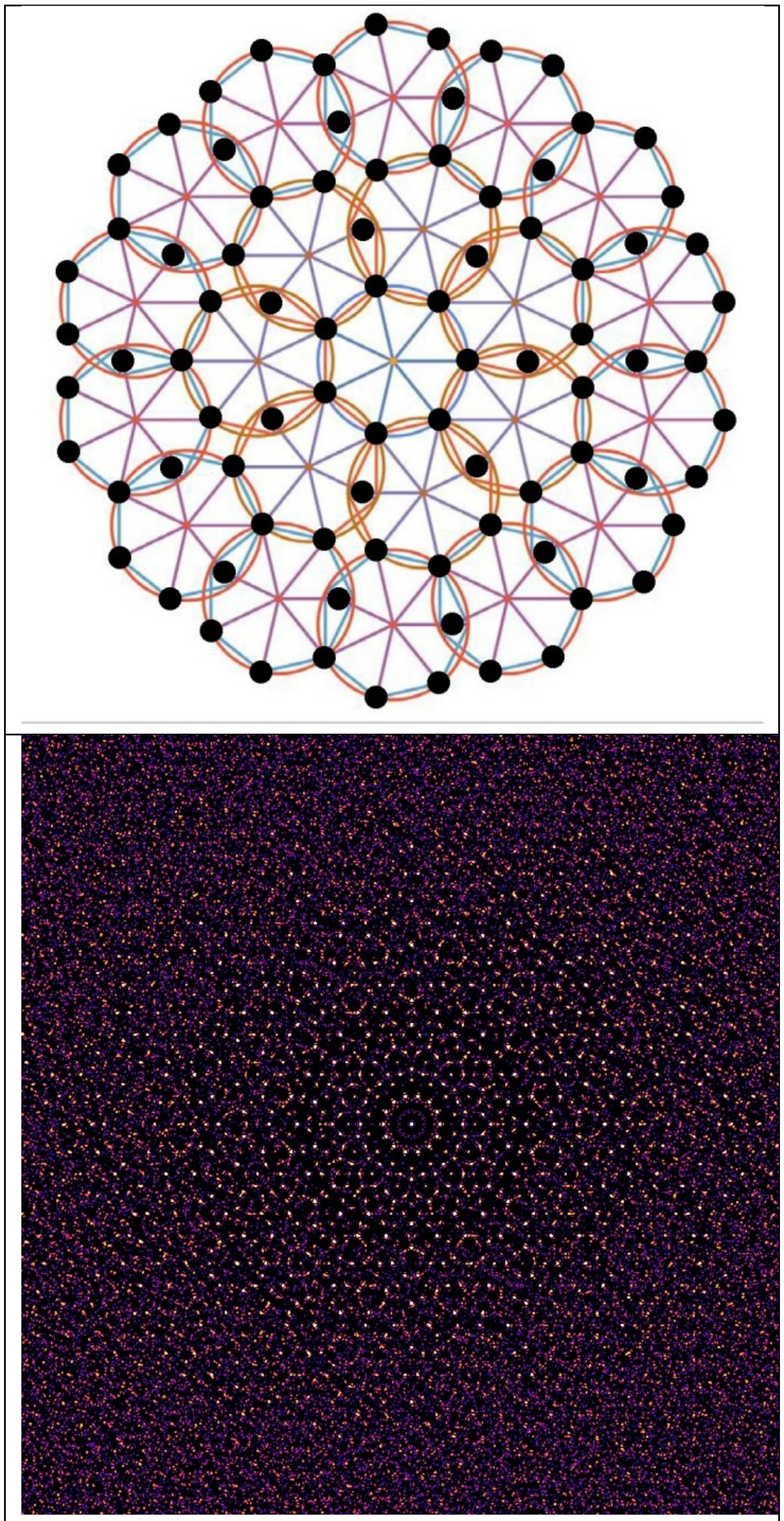

**Fig.3. Top: d**escription of the 22 cells distribution of 7-fold distorted heptagons (84 black atoms) and the corresponding super-resolved diffractogram (bottom).

Sevenfold symmetries have been found experimentally in silica polymorphs [41]. The best experimental images and movies showing the sevenfold symmetry are probably from Pinshane et al. [42], using low-voltage, aberration-corrected high-resolution TEM at 80 kV. Here we use the images provided in the movie 1242248s4.avi (downloadable from the supplementary materials of [42]) to extract a typical $Si_7O_7$ heptagon pattern and to compute its S-Dirac diffractogram. The 7-fold pattern, time-averaged on 37 slices and inverted, is represented on Fig. 4 *top*. Under these given imaging conditions, visibility is limited to Si atoms. A lot of heptagons are visible in the original images, probably because Si-O-Si has a broad distribution of bonding angles, which provides the necessary compliance and flexibility of the 7-fold patterns. The 3 D representation at the top right shows that the spots are surrounded by a significant amount of noise, even if the quality of these movies is exceptional. After S-Dirac data treatment (bottom images), the noise is fully suppressed, and the spots are replaced by Diracs located at the maximum probability to find Si atoms. The dark background is necessary to pad the image without any discontinuity, to compute the super-resolved diffractogram.

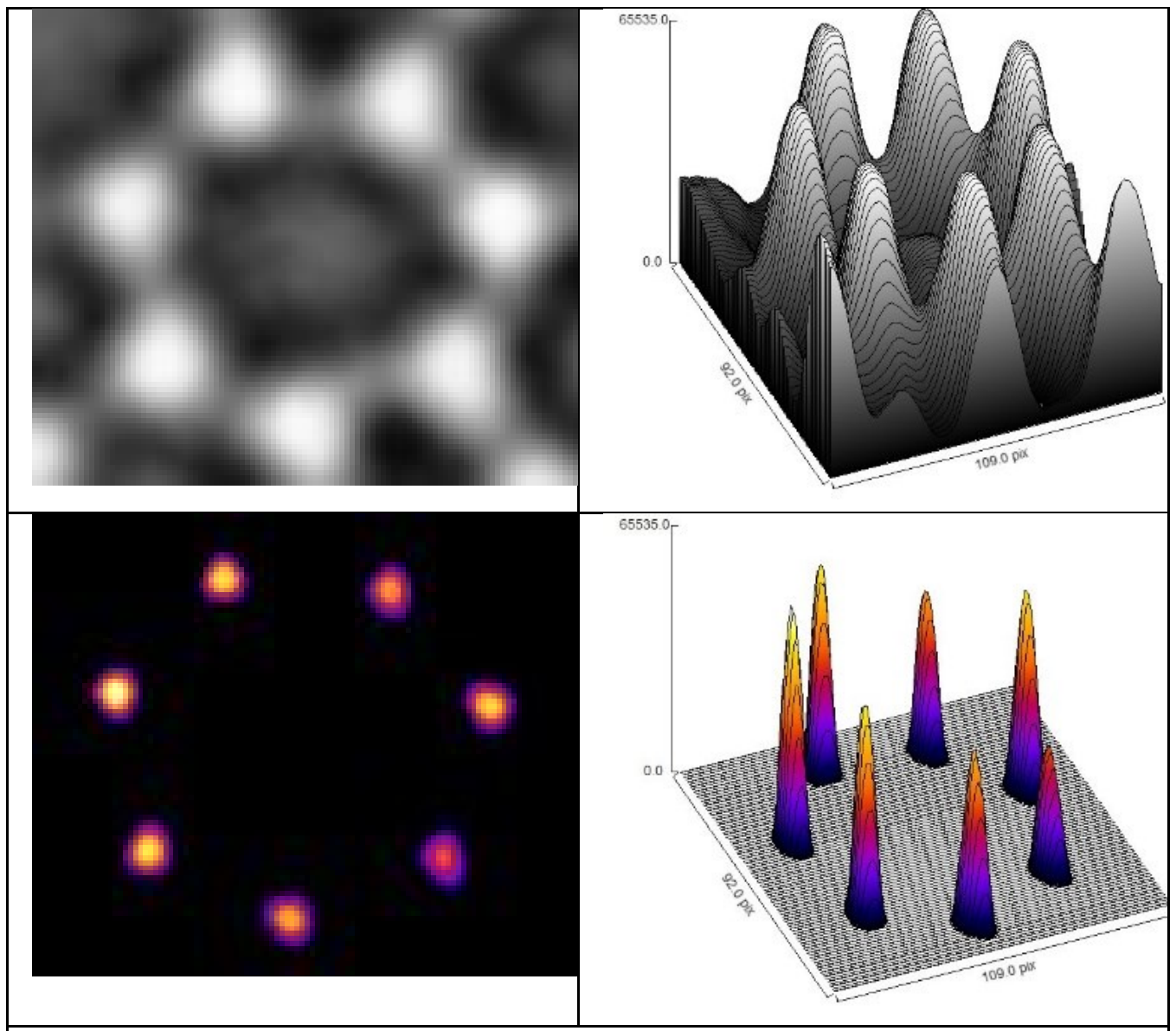

**Fig.4.** *Top left*: time-averaged HRTEM image of an heptagonal $Si_7O_7$ pattern, where bright spots correspond to Si atoms.

*Right :* 3d representations. *Bottom left:* corresponding S-Dirac image, in real space, consisting of sparse Diracs located at the maximum probability to find a silicon atom.

Traditional tools to compute the diffractogram, such as the Digital Micrograph program, [43] provide the diffraction pattern of Fig. 5 top when applied to the original HRTEM image of Fig. 4 top. It is clear that this classical commercial tool fails to obtain a relevant image in the reciprocal space, because the computed diffractogram is blurry and obviously unworkable. On the contrary, the bottom S-Dirac diffractogram is very detailed and precise. All the peaks are clearly identified, owing to the super-resolution steps. Hence the S-Dirac methodology is very useful to obtain a relevant diffractogram even for few atoms (down to 2), which was completely impossible with previous state of the art tools.

The spatial averaging of 43 pre-aligned $Si_7O_7$ heptagonal patterns taken from the movie 1242248s4.avi is represented on Fig. 6. The top left figure is the projected maxima of the stack. It shows the broad distribution of possible heptagonal configurations. The average pattern is represented on the top right, and the corresponding S-Dirac diffractogram is represented at the Fig. 6 bottom.

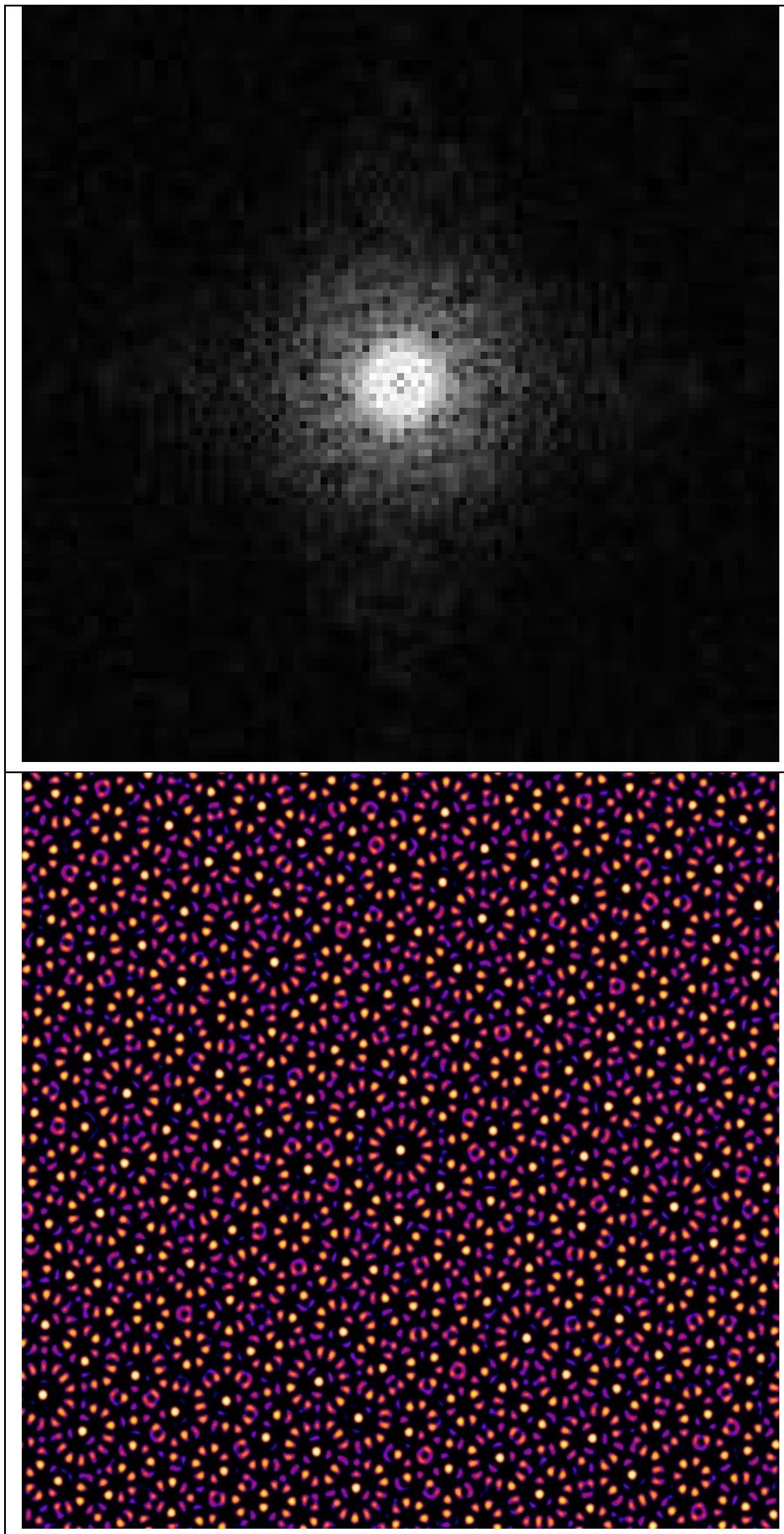

**Fig.5.** *Top*: Diffractogram of Fig. 5 top classicaly computed from the original image using the Gatan Digital Micrograph® Software.

*Bottom*: S-Dirac diffractogram obtained from the Fig. 5 bottom and from the S-Dirac algorithm.

Subtle differences are found between all experimental S-Dirac diffractograms, hence they should not be considered as “absolute” references of an experimental diffraction pattern for the heptagonal arrangement of atoms. Meanwhile these patterns provide a significant insight into possible signatures of the sevenfold symmetry in reciprocal space.

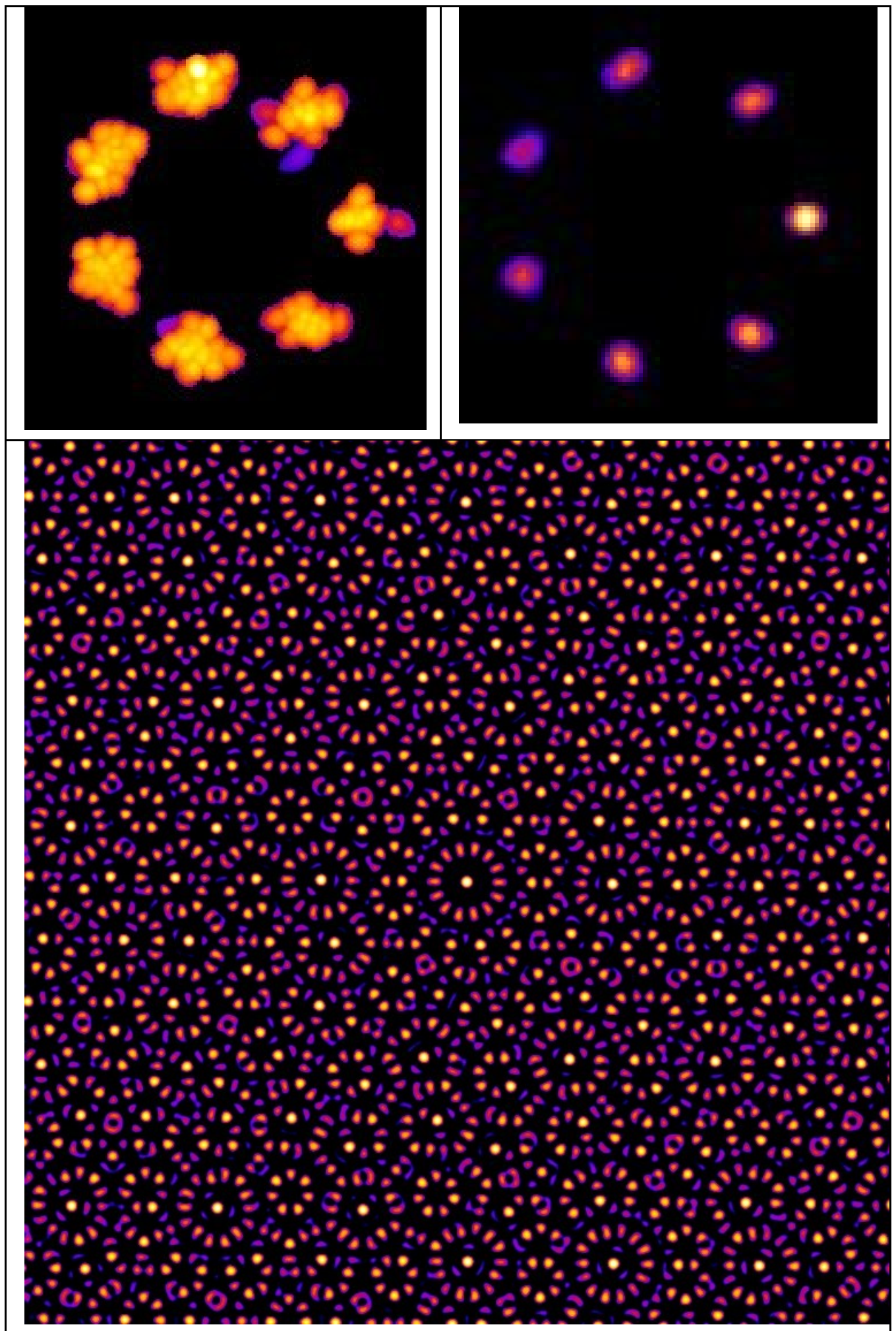

**Fig.6. Spatial-averaging of sevenfold patterns.**

*Top left:* projected maxima of $Si_7O_7$ in real space, showing the broad distribution of the 43 variants. *Top right:* average positions of $Si_7O_7$ heptagons. *Bottom*: S-Dirac diffractogram of the spatially-averaged heptagon.

Although there are many differences between diffractograms, because of the broad distributions of interbond distances and angles in real space, the diffractograms mostly consist in rings having 7 or 14 spots surrounded by complex patterns to fill the unavoidable gaps. There is a subtle balance between local order and “unexpected” configurations. By comparing hundreds of configurations, the central ring of 14 spots is one of the most stable and brightest pattern to identify the sevenfold symmetry in noisy experimental diffractograms.

Sevenfold symmetries in real and reciprocal space are fascinating from a mathematical and a physical point of view, but experimental data remain extremely limited. The heptagon symmetry is among the most unstable and no experimental diffractogram was published before. Yet the number of possible sevenfold structures is probably unlimited, and in the case of $Si_7O_7$, the distribution of atomic positions is very broad, hence the possible diffractograms are really numerous. Here the S-Dirac algorithm is used to compute the time-averaged and space-averaged diffractograms in these difficult cases. More generally, this method works for all real-space structures consisting of at least 2 atoms. Hence the S-Dirac algorithm is ideal to study the structure of interfaces or the most unexpected experimental or theoretical arrangement of atoms. The method is also valid in hyperspaces of higher dimensions, but the limits are dictated by the number of points in the datacube. The experimental noise is likely to shift the Diracs, and a picoscopic accuracy is obtained only when the noise is below a computable threshold [39].

In summary, an overview of the sevenfold symmetry in real or reciprocal spaces has been presented. Experimental and theoretical diffractograms have been computed using the S-Dirac method. Using this algorithm, it is now possible to analyze the most complex interfacial structures such as 2D materials [40] in real and reciprocal hyperspaces. More generally, this study provides compelling evidence that the S-Dirac is an interesting modeling tool for HRTEM or HRSTEM images. The extreme noise removal and the reconstruction of images into a sum of Diracs precisely located at the most probable atomic locations greatly enhances image interpretation. Combined with aberration- corrected microscopes, this novel algorithm developed for extracting atomic positions offers a promising solution to the complex challenges of structural characterization and modeling in fields such as biology, chemistry, and the semiconductor industry. Future research may also focus on exploring the potential applications of sevenfold symmetries in novel materials and biological systems, to better understand their properties and applications.

## **Acknowledgements**

I thank LETI for funding this work and the many microscopists who published the images that enabled the development of this method, and lastly the literature in the field of denoising and super-resolution that inspired this work.

## **Statements**

The author declares his commitment to the highest standards of inclusion and ethics. The patents FR3118254 and FR3118256 and all subsequent patents are available for licensing. All data that support the findings of this study are available within the article and from the corresponding author upon reasonable request.